\documentclass[aps,prd,nofootinbib,twocolumn,superscriptaddress,floatfix,notitlepage]{revtex4-2}

\usepackage{graphicx}
\usepackage[dvipsnames]{xcolor}
\usepackage{tikz}
\usetikzlibrary{positioning,arrows.meta,calc,decorations.pathmorphing}
\usepackage{amsmath,amsfonts,amssymb}
\usepackage{verbatim}
\usepackage{enumitem}
\usepackage{aas_macros}
\usepackage{comment}
\usepackage[breaklinks,colorlinks,urlcolor=blue,citecolor=blue,linkcolor=magenta]{hyperref}

\newcommand{\td}{{\rm d}}
\newcommand{\be}{\begin{equation}}
\newcommand{\ee}{\end{equation}}
\newcommand{\bea}{\begin{equation} \begin{aligned}}
\newcommand{\eea}{\end{aligned} \end{equation}}
\def\lsim{\mathrel{\raise.3ex\hbox{$<$\kern-.75em\lower1ex\hbox{$\sim$}}}}
\def\gsim{\mathrel{\raise.3ex\hbox{$>$\kern-.75em\lower1ex\hbox{$\sim$}}}}

\newcommand{\papertitle}{From Light Seeds to Quasars via Little Red Dots}

\begin{document}

\title{\papertitle}

\author{Juan Urrutia}
\email{juan.urrutia@ift.csic.es}
\affiliation{Instituto de Física Teórica UAM/CSIC, C/ Nicolás Cabrera 13--15, Universidad Autónoma de Madrid}

\author{Malcolm Fairbairn}
\email{malcolm.fairbairn@kcl.ac.uk}
\affiliation{King's College London, Strand, London, WC2R 2LS, United Kingdom}

\author{Ville Vaskonen}
\email{ville.vaskonen@kbfi.ee}
\affiliation{Keemilise ja Bioloogilise F\"u\"usika Instituut, R\"avala pst. 10, 10143 Tallinn, Estonia}

\author{John Ellis}
\email{john.ellis@cern.ch}
\affiliation{King's College London, Strand, London, WC2R 2LS, United Kingdom}
\affiliation{Theoretical Physics Department, CERN, Geneva, Switzerland}

\begin{abstract}
If black holes (BHs) grow below the Eddington rate, the quasars observed at $z \gtrsim 7.5$ can only be formed by heavy seeds. We argue that a BH growing faster is hidden in an opaque envelope that shines red at its Eddington luminosity, appearing as a Little Red Dot (LRD). Fitting merger-triggered growth to the masses of the quasars and to the LRDs, we find that the envelopes give light seeds the $e$-folds of growth they lack, and that the {abundance and luminosity functions of LRDs require} a BH in nearly every massive halo. The remnants of Pop-III stars are abundant enough, whereas seeds from Lyman--Werner direct collapse are too rare. Even abundant seeds are disfavoured above $\sim10^5M_\odot$.
\\ \\
\noindent
KCL-PH-TH/2026-35, CERN-TH-2026-366
\end{abstract}

\maketitle

\noindent\textbf{Introduction -- } Quasars powered by black holes (BHs) heavier than $10^9M_\odot$ have been observed at $z>7.5$~\cite{Wang:2021j0313,Yang:2020j1007,Fan:2022fhc}, less than $700\,$Myr after the Big Bang. Eddington growth is exponential, with every $e$-fold in mass growth lasting a Salpeter time~\cite{Salpeter:1964} of around $45\,$Myr. The remnant of a Pop-III star of order $100 \, M_\odot$~\cite{Regan:2024seeds} would need more than the available $700\,$Myr of uninterrupted accretion at that rate to reach $10^9M_\odot$, longer than the age of the Universe at $z=7.5$~\cite{Haiman:2001}. This is, in essence, the problem of the BH seeds~\cite{2020ARA&A..58...27I}.

Two solutions have been proposed. The first keeps the light seeds, which the first stars leave in the majority of haloes, and assumes that they can grow above the Eddington rate in short episodes~\cite{Volonteri:2005,Madau:2014,Pezzulli:2016}. It implies a population of BHs caught in those episodes that could be as common as the light seeds. The second requires the seeds to be heavy, originating from gas that cannot fragment, and collapses directly into a BH of $10^4$--$10^6M_\odot$~\cite{Bromm:2003,Begelman:2006}. Such a seed could grow into a quasar without exceeding the Eddington rate. However, heavy seeds are expected to be rare~\cite{Dijkstra:2014dcbh,Habouzit:2016dcbh,Regan:2024seeds,OBrennan:2025}, because they require a metal-free halo exposed to a strong Lyman--Werner background. The signature of direct collapse would be
a BH born as massive as the stars of its host~\cite{Agarwal:2013,Natarajan:2017}.~\footnote{Exotic seeds such as primordial BHs~\cite{DeLuca:2025nao,Zhang:2025oyl,Haehnelt:2026dzm} have also been proposed, but are not discussed here.} 

This debate has been reframed by the discovery of the Little Red Dots (LRDs)~\cite{Matthee:2023utn,Greene:2024phl,Kokorev:2024kqm,2024arXiv240403576K}, a population of compact red sources with broad Balmer lines at $z\simeq4$--$8$. They are about a hundred times more common than UV-selected quasars of similar magnitude~\cite{Kokorev:2024kqm}. Their V-shaped spectra~\cite{Setton:2024}, weak X-rays~\cite{Yue:2024yti,Ananna:2024jug} and Balmer breaks point to a BH wrapped in dense gas~\cite{Naidu:2025rpo,deGraaff2025,2026Natur.649..574R,Begelman:2025upi,2025ApJ...980L..27I}. JWST has also found a few BHs as massive as their hosts, such as the LRD QSO1~\cite{QSO1:2025} and the X-ray quasar UHZ1~\cite{Bogdan:2024,Natarajan:2024}, the signature expected of heavy seeds. This has led to the interpretation of the LRDs as heavy seeds at or soon after their birth~\cite{Pacucci:2026dcbh,Jeon:2025dcbh,Chon:2026}.

\begin{figure}
\centering
\includegraphics[width=\columnwidth]{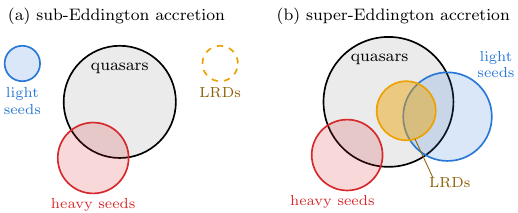}
\caption{(a) Sub-Eddington accretion allows heavy seeds to evolve into quasars, but no region of this parameter space can explain the majority of the LRDs. (b) With spurts of Super-Eddington accretion, every fit to the LRDs can also explain quasars, but only with light seeds: there are insufficient heavy seeds to fit both.}
\label{fig:venn}
\end{figure}
\begin{figure*}
\centering
\includegraphics[width=\textwidth]{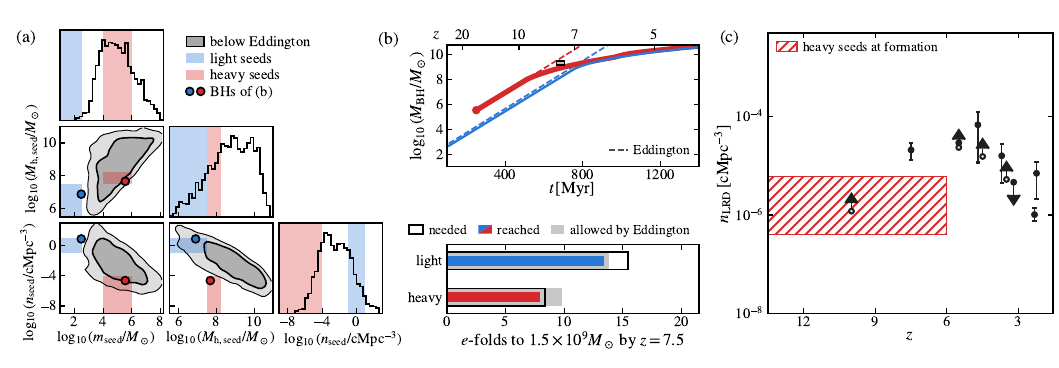}
\caption{\textbf{Fit to the quasars capping growth below the Eddington rate } (a) Seed mass, halo mass of seeding and seed density {(both at $z=10$)} in the fit to the quasars restricted to be sub-Eddington (grey), compared with light seeds, the remnants of Pop-III stars (blue)~\cite{Regan:2024seeds}, and heavy seeds as rare as Lyman--Werner direct collapse (red)~\cite{Dijkstra:2014dcbh,OBrennan:2025}. The dots are the best fits in each region. (b) Growth of these two seeds in the same host (top) and their $e$-folds (bottom): the light seed needs more $e$-folds (black) than the Eddington limit allows (grey) and falls short of the quasars (box). (c) Envelopes of heavy seeds at their formation (hatched) compared with the measured abundance of LRDs~\cite{2026arXiv260700084K,2026arXiv260407138R,Kokorev:2024kqm,2025arXiv250902662M,2024arXiv240403576K,2025arXiv250408032M,2026ApJ...999...31Z,2025ApJ...995...21T,Ma:2026ele}.}
\label{fig:sub}
\end{figure*}

In this Letter, a sequel to Ref.~\cite{Urrutia:2026ejd}, we show that the LRDs disfavour rare heavy seeds and do not require exotic ones. In Ref.~\cite{Urrutia:2026ejd} we found that the sizes, abundance and luminosity functions of the LRDs are reproduced if they are regular galaxies compacted by major mergers, whose BHs are fed temporarily above the Eddington rate inside an opaque envelope that shines as a red photosphere. The LRDs are then BHs growing above the Eddington rate, as has been proposed in Refs.~\cite{Inayoshi:2025first,Begelman:2025upi,Dekel:2025lrd,ChenMo:2026,Trinca:2024}.

The new element is the inference. We fit the model to the quasars, ask which population of LRDs it then predicts, and finally fit both. Growth above the Eddington rate largely erases the memory of the seed mass, so the quasars can be made from light or heavy seeds. The abundance of the seeds, however, is not erased. An LRD phase is short, so although only a small fraction of the haloes massive enough to host an LRD are seen as one at any given time, most of them must hold a BH. Light seeds provide this naturally, whereas the rarer heavy seeds do not. This concerns the population as a whole. Individual LRDs such as QSO1~\cite{QSO1:2025} may still host heavy seeds. Fig.~\ref{fig:venn} compares the two growth scenarios.

\vspace{4pt}\noindent\textbf{Astrophysical Model -- } We use the model of Ref.~\cite{Urrutia:2026ejd}, which invokes sporadic BH growth episodes triggered by mergers. Between mergers the BH grows smoothly with its host, below the Eddington rate. This growth is set by the gas supply of the host and adds no parameter to the fit. A major merger can remove most of the angular momentum of the gas of a galaxy, which contracts to its centre~\cite{1996ApJ...471..115B,2014MNRAS.438.1870D}, forms stars in a burst and feeds the BH~\cite{2005Natur.433..604D,2008ApJS..175..356H}, at a rate that can far exceed its Eddington rate.

The model has nine parameters. Five describe the properties of the merger. The probability that a major merger removes the angular momentum is $p_{\rm BH}$ and $\xi^2$ is the fraction of its specific angular momentum that the gas keeps. The share of the compacted gas that the BH can accrete is given by $f_{\rm BH}^{\rm c}$, whatever its mass~\cite{Lupi:2015wxp} (see Supplemental Material), and $\epsilon_*^{\rm c}$ is the efficiency of star formation per free-fall time in the compacted gas. The BH is enveloped, as described below, while the compacted gas feeds it above $f_{\rm Edd}^{\rm thr}$ times its Eddington rate. The other four parameters describe the seeds. The mass of the seed is denoted by $m_{\rm seed}$, seeding starts at redshift $z_{\rm seed}$ in haloes above the mass $M_{\rm h,seed}$, and continues later in the haloes that reach the same virial temperature. Each of these haloes gets a seed with probability $f_{\rm occ}$. Together, $z_{\rm seed}$, $M_{\rm h,seed}$ and $f_{\rm occ}$ fix the number density of the seeds,
\bea \label{eq:nseed}
    &n_{\rm seed}(z) = \int_{M_{\rm thr}(z)}^{\infty}\!\td M\,\frac{\td n_{\rm h}(z)}{\td M} \left[1-(1-f_{\rm occ})^{M/M_{\rm thr}(z)}\right] , \\
    &M_{\rm thr}(z) = M_{\rm h,seed}\left(\frac{1+z_{\rm seed}}{1+z}\right)^{3/2} ,
\eea
where $\td n_{\rm h}(z)/\td M$ is the halo mass function~\cite{Sheth:1999su} and $M_{\rm thr}$ is the halo mass at the virial temperature of seeding.\footnote{A halo of mass $M$ has about $N=M/M_{\rm thr}$ progenitors that crossed the threshold, each seeded with probability $f_{\rm occ}$, so it holds at least one seed with probability $1-(1-f_{\rm occ})^N$. Eq.~\eqref{eq:nseed} counts these haloes.}

\begin{figure*}
\centering
\includegraphics[width=\textwidth]{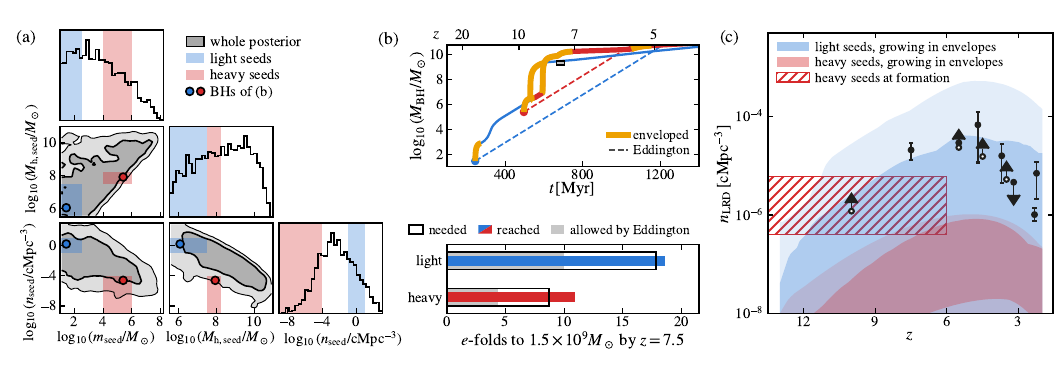}
\caption{\textbf{Fit to the quasars allowing growth above the Eddington rate} (a) As Fig.~\ref{fig:sub}(a): the posterior now includes the light seeds. (b) As Fig.~\ref{fig:sub}(b), for the two dots of (a): both seeds reach the quasars, and most of their growth happens in enveloped phases (orange). (c) Abundance of LRDs predicted by the samples inside the blue and red regions of (a) (bands: $68\%$ and $95\%$ of the samples). Only light seeds reach the data. Hatched region and data as in Fig.~\ref{fig:sub}(c).}
\label{fig:super}
\end{figure*}

In addition to the LRD data, which we fit as in Ref.~\cite{Urrutia:2026ejd}, we fit the model to the BH masses of the quasars. Their contribution to the likelihood is a Poisson lower limit on the number of BHs above the measured masses in the volume of the searches, with the masses of the model smeared by {$0.3\,$dex, below the} uncertainty of the virial estimates (see the Supplemental Material for details). For consistency, we also require that the mass density of BHs at $z=2$, where we stop the simulation, does not exceed the local one~\cite{Marconi:2003tg,Shankar:2007zg}. We fit the masses of the quasars first with growth limited to the Eddington rate, then without this limit, and finally together with the LRD data. In each case we compute the population of LRDs that the fit predicts.

\vspace{4pt}\noindent\textbf{Sub-Eddington growth -- } We first fit the model to the masses of the quasars with the growth capped at the Eddington rate. 
{The sub-Eddington fit in Fig.~\ref{fig:sub}(a) favours seed masses typical of direct collapse, $10^4$--$10^6M_\odot$, whereas Pop-III remnants are too light.} {Seeds as rare as direct collapse, $\lesssim10^{-4}\,{\rm cMpc^{-3}}$, are allowed, but almost only if they form in haloes far heavier than the atomic-cooling haloes where direct collapse takes place. Such haloes are rare, and the progenitors of the hosts of the quasars are among them, so every host receives a seed. If the same number of seeds is instead placed randomly among the much more numerous atomic-cooling haloes, most hosts of the quasars are left without one.}

At sub-Eddington rates independently of the supply, a BH grows by at most an $e$-fold every Salpeter time, $t_{\rm Sal}\simeq45\,$Myr~\cite{Salpeter:1964}. Fig.~\ref{fig:sub}(b) follows a BH at the best-fit point of the direct-collapse region, a seed of $3.5\times10^5M_\odot$ born at $z=16$. It needs to grow by $8.4$ $e$-folds to reach $1.5\times10^9M_\odot$ and between its birth and $z=7.5$ the Eddington limit allows $9.8$. It gains $7.9$ and reaches $10^9M_\odot$, within the virial-mass uncertainty. A light seed of $300M_\odot$ born at $z=38$, on the other hand, stops at $1.9\times10^8M_\odot$. It needs $15.4$ $e$-folds and the limit allows only $13.9$~\cite{Haiman:2001}, which is why heavy seeds were proposed as a solution. 

In this growth scenario, the only enveloped BHs are heavy seeds as they form, i.e., quasi-stars~\cite{Begelman:2006,Begelman:2008}. However, Lyman--Werner direct collapse makes at most $10^{-4}$ seeds per ${\rm cMpc^3}$ at $z=10$~\cite{Dijkstra:2014dcbh,OBrennan:2025}, and a quasi-star lasts a few Myr~\cite{Volonteri:2010qs,Ball:2011}. {To estimate the number density of this form of envelope}, we take this as the number of seeds formed at a constant rate between $z=20$ and $6$, over $750\,$Myr. The density of envelopes at any time between $z=20$ and $6$ is then $n_{\rm env}\simeq10^{-4}\,{\rm cMpc^{-3}}\,t_{\rm env}/750\,{\rm Myr}$. Even if each lasted a Salpeter time, $t_{\rm env} = t_{\rm Sal}$~\cite{Coughlin:2024}, the envelopes would be three to five times fewer than the LRDs near $z\simeq6$, see Fig.~\ref{fig:sub}(c). They also form in atomic-cooling haloes, but these are {about a hundred} times lighter than the hosts of the LRDs ($10^{7.5}$--{$10^{8.2}$}$M_\odot$ against $\sim10^{10}M_\odot$)~\cite{Regan:2024seeds, Hutsi:2026lrd}. At the higher abundance inferred from Ref.~\cite{Chon:2026}, newborn heavy seeds could match the LRD counts. However, about a third of the observed LRDs outshine even a newborn $10^6M_\odot$ seed at its Eddington limit (see Supplemental Material).

We conclude that, if accretion is below the Eddington rate, forming the quasars requires heavy seeds, and most LRDs cannot be generated.

\vspace{4pt}\noindent\textbf{Super-Eddington growth -- } We now fit the masses of the quasars without the cap and compute the number density of BHs that are enveloped in the super-Eddington growing phase.

When a BH is fed above the Eddington rate, the photons are trapped in the photon trapping region, so the light that escapes stays at about the Eddington luminosity~\cite{1979MNRAS.187..237B,Abramowicz:1988sp,Inayoshi:2016hyper}. This is enough to hold up the gas around the BH for as long as the gas is ionised. Below about $4500\,$K hydrogen recombines and the opacity drops, so the photosphere cannot be cooler by construction. It sits near this temperature (cf.\ the Hayashi limit of cool stars~\cite{Hayashi:1961}), whether the gas is held in place or flows out as a wind. The result is an envelope that is red, opaque and about as bright as the Eddington luminosity of the BH, as in the case of quasi-stars~\cite{Begelman:2006,Begelman:2008,Begelman:2025upi} and in other models of LRDs~\cite{2025ApJ...980L..27I,Naidu:2025rpo,2025MNRAS.544.3407K}.
How far below these rates the envelope survives is not known. We assume that it lasts while the BH is fed above a threshold, $f_{\rm Edd}^{\rm thr}$ times its Eddington rate, and leave the threshold free to fit. A BH fed above the Eddington rate gains mass quickly, which raises its Eddington rate. For a supply that does not increase with time, the BH falls below the threshold within $t_{\rm Sal}/f_{\rm Edd}^{\rm thr} \simeq 20\,$Myr, and the enveloped phase ends.

\begin{figure*}
\centering
\includegraphics[width=\textwidth]{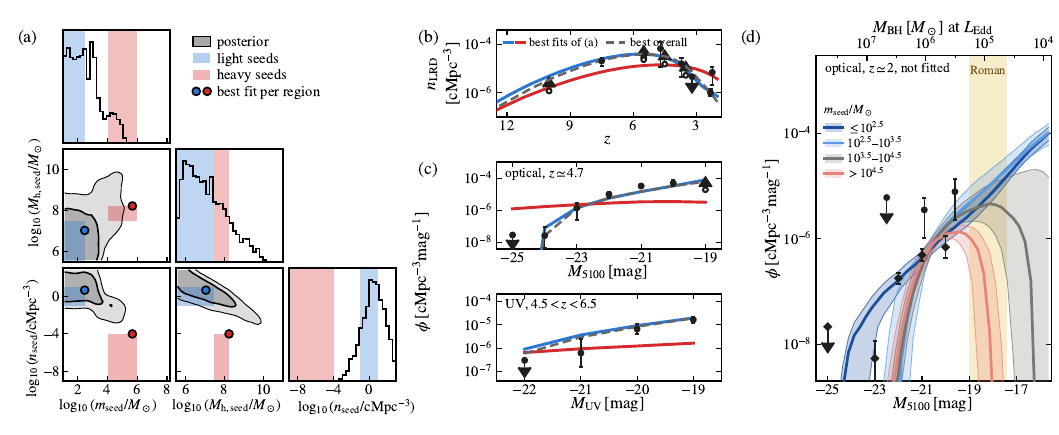}
\caption{\textbf{Joint fit to the quasars and the LRDs.} (a) As in Fig.~\ref{fig:sub}(a). (b) LRD abundance and (c) luminosity functions for the best fits with light seeds (solid blue) and rare heavy seeds (solid red), and the overall best fit (grey dashed). Data as in Fig.~\ref{fig:sub}(c) and Refs.~\cite{2025arXiv250408032M,Kokorev:2024kqm}. For rare heavy seeds the optical luminosity function is too flat. {(d) Optical luminosity function at $z\simeq2$ (not fitted) for different seed masses (median and $68\%$), with data from Refs.~\cite{2026arXiv260700084K,Ma:2026ele}; yellow: magnitudes that the Nancy Roman telescope will probe.}}
\label{fig:story}
\end{figure*}

Fig.~\ref{fig:super}(b) follows a BH at the best point inside the range of the first stars: a light seed born at $z=16$, in the same host as Fig.~\ref{fig:sub}(b). It needs to grow by $17.8$ $e$-folds to reach $1.5\times10^9M_\odot$. It gains $18.6$ and reaches $3\times10^9M_\odot$. More than half of these $e$-folds come in two enveloped phases. A heavy seed of $2.5\times10^5M_\odot$ born at $z=9.6$ ends at $1.4\times10^{10}M_\odot$. The enveloped phases provide most of the $e$-folds of BH growth.

Envelopes now form not only at the births of the seeds, as in the heavy-seed scenario, but in every super-Eddington phase. We find that the masses of the quasars alone do not fix the abundance of the LRDs, because the LRDs are not an inevitable outcome of the model. If a compaction is less severe, or the BHs are heavier, or a smaller fraction of the gas goes into the BH, there is no detectable LRD. With light seeds, the $95\%$ region of $n_{\rm LRD}$ at $z=5.5$ allowed by the quasars ranges from zero to $5\times10^{-4}\,{\rm cMpc^{-3}}$ (see Fig.~\ref{fig:super}(c)). The measured abundance of $3\times10^{-5}\,{\rm cMpc^{-3}}$ lies in the upper part of this range: $17\%$ of the light-seed samples reach it. The observed abundance is therefore a natural outcome of the models that grow light seeds into the quasars, not a fine-tuned one. In contrast, heavy seeds as rare as predicted by direct collapse reach the measured abundance in none of the draws.

\vspace{4pt}\noindent\textbf{Results -- } We show in Fig.~\ref{fig:story} the joint fit to the quasars and LRDs. Nearly every sample of the fit to the LRDs alone~\cite{Urrutia:2026ejd} also accounts for quasars, and its posterior agrees with the joint one (see Supplemental Material).

{Among BHs that reach quasar masses, those born from light seeds typically spend only $\mathcal{O}\left(1\%\right)$ of the time from birth to $z=7.5$ in an envelope. They gain over half their $e$-folds there but less than $1\%$ of their final mass. For rare heavy seeds this time fraction rises to $39\%$. Long, slow bursts partly compensate for their scarcity. The fit still predicts too few faint LRDs and too many bright ones (Fig.~\ref{fig:story}(c)).}

The joint fit requires a BH in at least $90\%$ of the haloes above $3\times 10^{10}M_\odot$ at $z=5$. {Pop-III remnants are common enough~\cite{Regan:2024seeds}. Seeds from Lyman--Werner direct collapse are too rare~\cite{Dijkstra:2014dcbh,Habouzit:2016dcbh,OBrennan:2025}, even if placed in the progenitors of LRD hosts. The Bayes factor in favour of Pop-III remnants exceeds $500$.}

{Rapid growth largely erases the memory of the seed mass. We obtain only an upper limit, $m_{\rm seed} \leq 10^5M_\odot$ at $95\%$ confidence. Pop-III remnants fit nearly as well as seeds of $10^4M_\odot$. So do $\sim10^3M_\odot$ seeds from runaway collisions in star clusters~\cite{Devecchi:2009nsc,Devecchi:2012nsc}, expected to be common. The heavier seeds proposed in Ref.~\cite{Chon:2026} remain disfavoured despite their high abundance. However, larger observational uncertainties would weaken the preference for lighter seeds (see Supplemental Material).}

{Three observations could test this picture. First, dynamical masses could establish whether LRDs shine near the Eddington limit. If so, LRDs with $-23<M_{5100}<-20$ host BHs of $4\times10^5$--$6\times10^6M_\odot$, one to two orders of magnitude below the virial estimates. Electron scattering in the envelope could broaden the lines and inflate these estimates~\cite{2026Natur.649..574R,Urrutia:2026ejd}. The only dynamical mass so far agrees with the virial estimate for QSO1~\cite{QSO1:2025}, which may host a rare heavy seed. Secondly, the faintest LRDs probe the seed mass. With light seeds the optical luminosity function keeps rising down to $M_{5100}=-17$. The best fit with seeds of $2.5\times10^5$--$10^6M_\odot$ predicts a cutoff near $-18.5$. The contrast is largest at $z\simeq2$, where only BHs that have barely grown can still be enveloped. There, seeds above $10^{4.5}M_\odot$ leave ten times fewer LRDs at $-19<M_{5100}<-18$ than lighter ones [Fig.~\ref{fig:story}(d)], a range that the Roman deep fields~\cite{Zasowski:2025gki} will reach over $19\,{\rm deg}^2$. Thirdly, gravitational-wave measurements by observatories such as LISA~\cite{LISA:2024hlh} will probe BHs of these mass scales~\cite{Sesana:2007sh,Klein:2015hvg,Ricarte:2018mzn,Ellis:2023iyb,McCaffrey:2024xpt} and shed new light on the true masses of the BHs responsible for the LRDs.}

\vspace{4pt}\noindent\textbf{Conclusions -- } We now summarise what we have learnt about the formation of quasars via LRDs (see Fig.~\ref{fig:venn}):
\begin{itemize}

    \item Light seeds can produce the $z>7.5$ quasars only if they accrete above the Eddington rate. Assuming growth bursts are triggered by mergers, the growth needed to get the quasars implies an abundance of LRDs compatible with what is observed. 
    
    \item The LRD data require abundant seeds. The remnants of Pop-III stars are abundant enough, whereas heavy seeds from Lyman--Werner direct collapse are not, and even abundant seeds are disfavoured above $\sim 10^5\,M_{\odot}$. The enveloped phases give light seeds most of their $e$-folds of growth, but little of their final mass. 

    \item{Our conclusions are testable with measurements of more dynamical masses and the faint ends of the LRD luminosity functions, which should extend down to magnitudes of $M_{5100}=-17$, as Roman can check at $z\simeq2$.}

\end{itemize}

\begin{samepage}
{LRDs reveal that the seeds of quasars must have been common, and how light seeds grow into quasars.}\par
\end{samepage}

\begin{acknowledgements}
The work of J.E. and M.F. was supported by the United Kingdom STFC Grants ST/T000759/1, ST/X000753/1 and ST/C004231/1 (UKRI4231). The work of V.V. was supported by the Estonian Research Council grants TARISTU24-TK3, TARISTU24-TK10, and the Centre of Excellence programme TK202 of the Estonian Ministry of Education and Research. J.U. acknowledges support from grant RYC2024-049805-I, funded by MICIU/AEI/10.13039/501100011033 and by the European Social Fund Plus (ESF+), and from the Ayudas de Excelencia RYC-MaX 2024 programme of the Spanish National Research Council (CSIC).
\end{acknowledgements}

\bibliographystyle{JHEP}
\bibliography{letter_extra}

\clearpage
\onecolumngrid
\section*{Supplemental Material}

\subsection*{Quasar likelihood}
The model does not follow the full life-cycles of the quasars, so it does not predict their luminosity function, which we do not use. We require only that it contains at least the heaviest BHs observed in quasars, at the same redshift and in the same volume. The model gives the BH mass function at redshift $z$,
\be \label{eq:n_bh}
    \frac{\td n_{\rm BH}(z)}{\td m} = \int\!\td\ln M_{\rm h}\,\frac{\td{n_{\rm h}}(z)}{\td\ln M_{\rm h}}\,P(m\,|\,M_{\rm h},z) \,,
\ee
where $\td {n_{\rm h}}(z)/\td\ln M_{\rm h}$ is the halo mass function and $P(m\,|\,M_{\rm h},z)$ the probability that a halo of mass $M_{\rm h}$ holds a BH of mass $m$~\cite{Urrutia:2026ejd}. The likelihood compares it with the measured masses of Table~\ref{tab:quasars}. These are single-epoch virial estimates from the Mg\,II line, which scatter around the true masses by $0.4$--$0.55\,$dex~\cite{Vestergaard:2009ii,Shen:2013pea}. We take $\sigma=0.3\,$dex, a demanding choice for the model, {since a smaller scatter moves fewer of its BHs above the measured masses,} and neglect the statistical errors, which are small in comparison. The expected number of BHs measured above $M$ in a redshift slice of the searches is therefore
\be \label{eq:mu_q}
    \mu(>M) = \Omega\int_{z_1}^{z_2}\!\td z\,\frac{\td^2 V}{\td z\,\td\Omega}
    \int\!\td m\,\frac{\td n_{\rm BH}(z)}{\td m}\;
    \frac12\,{\rm erfc}\!\left[\frac{\log_{10}M-\log_{10}m}{\sqrt2\,\sigma}\right] ,
\ee
where $\Omega = 20\,000\,{\rm deg}^2$ is the solid angle of the searches and the last factor is the probability that a BH of true mass $m$ is measured above $M$.

\begin{table}[b]
\caption{The quasars used in the likelihood. All masses are single-epoch virial estimates from the Mg\,II line. The errors are statistical and do not include the systematic uncertainty of the estimator.}
\label{tab:quasars}
\renewcommand{\arraystretch}{1.3}
\begin{tabular*}{0.6\columnwidth}{@{\extracolsep{\fill}}lccc}
\hline\hline
Quasar & $z$ & $M_{\rm BH}/M_\odot$ & Ref. \\
\hline
J0313--1806 & $7.64$ & $(1.6\pm0.4)\times10^{9}$ & \cite{Wang:2021j0313} \\
J1007+2115 & $7.52$ & $(1.5\pm0.2)\times10^{9}$ & \cite{Yang:2020j1007} \\
J1342+0928 & $7.54$ & $7.8^{+3.3}_{-1.9}\times10^{8}$ & \cite{Banados:2017unc} \\
J0100+2802 & $6.33$ & $(1.24\pm0.19)\times10^{10}$ & \cite{Wu:2015phw} \\
J1148+5251 & $6.42$ & {$10^{9.94\pm0.02}$} & \cite{Shen:2018ojb} \\
\hline\hline
\end{tabular*}
\end{table}

We use two redshift slices for the quasars listed in Table~\ref{tab:quasars}. The first, $7.5<z<8$, starts where the search of Ref.~\cite{Yang:2020j1007} identifies quasars by their non-detection in all optical bands, and contains three quasars. The second, $5.7<z<6.5$, starts at the lower limit of the SDSS search~\cite{SDSS:2005dqi}, and we include its two heaviest quasars. The upper edges are our choice. They matter little, because the number of BHs above a given mass falls steeply with redshift.

With $n_1$ BHs observed above $M_1$ and $n_2\ge n_1$ above $M_2<M_1$, the likelihood of a slice is the Poisson probability that the model holds at least as many,
\be \label{eq:L_q}
    {\cal L}_{\rm q} = 1 - e^{-\mu_1}\sum_{j=0}^{n_1-1}\frac{\mu_1^{j}}{j!} \;-\; e^{-\mu_2}\sum_{j=n_1}^{n_2-1}\frac{\mu_1^{j}}{j!}\sum_{i=0}^{n_2-j-1}\frac{(\mu_2-\mu_1)^{i}}{i!} \,,
\ee
where $\mu_1 = \mu(>M_1)$ and $\mu_2 = \mu(>M_2)$. {In the slice $7.5<z<8$ we require $n_1=2$ above $M_1=1.5\times10^{9}M_\odot$ and $n_2=3$ above $M_2=7.8\times10^{8}M_\odot$; in the slice $5.7<z<6.5$, $n_1=1$ above $M_1=1.2\times10^{10}M_\odot$ and $n_2=2$ above $M_2=10^{9.94}M_\odot$.} We also require that the mass density of BHs at $z=2$ does not exceed the local one,
\be \label{eq:L_rho}
    \ln{\cal L}_\rho = -\frac12\left[\frac{\max\!\left(0,\;\log_{10}\rho_{\rm BH}-\log_{10}\rho_{\rm loc}\right)}{\sigma_{\rm loc}}\right]^2, \qquad
    \rho_{\rm BH} = \int\!\td\ln M_{\rm h}\,\frac{\td {n_{\rm h}}}{\td\ln M_{\rm h}}\int\!\td m\;m\,P(m\,|\,M_{\rm h},z=2) \,,
\ee
where $\rho_{\rm loc} = 5\times10^{5}\,M_\odot\,{\rm cMpc^{-3}}$ is the local mass density of BHs~\cite{Marconi:2003tg,Shankar:2007zg} and $\sigma_{\rm loc} = 0.15\,$dex its uncertainty. The total log-likelihood is $\ln{\cal L} = \sum\ln{\cal L}_{\rm q} + \ln{\cal L}_\rho$, where the sum is over the two redshift slices.

\subsection*{The fits}

Our three fits share the priors listed in Table~\ref{tab:post}. That of $f_{\rm occ}$ extends down to $10^{-10}$, so that seeds as rare as predicted by direct collapse can form in atomic-cooling haloes. The first two fits use the quasar likelihood, with the growth capped at the Eddington rate in the first case, and without the cap in the second case. {With the cap, the gain of every burst is limited to Eddington growth over its duration, $M[\exp(t/t_{\rm Sal})-1]$, and every BH is capped at the mass that its seed reaches at the Eddington rate without pause.} The third fit adds the likelihood of the LRDs of Ref.~\cite{Urrutia:2026ejd} (abundance, sizes, UV and optical luminosity functions) with two changes: the optical bin at $M_{5100}=-20$~\cite{2025arXiv250408032M} is fitted and that at $-19$ enters as a lower limit, and the upper limit at $z\simeq2.2$ is replaced by the spectroscopic density of Ref.~\cite{Ma:2026ele}. {For comparison, we also show the fit to the LRDs alone of} Ref.~\cite{Urrutia:2026ejd}, with its likelihood and its prior $f_{\rm occ}\geq10^{-4}$. Although it does not use the quasars, the quasar likelihood adds less than $1$ to $-2\ln\mathcal{L}$ in $99.5\%$ of its samples and nothing in $85\%$. The chains are sampled with \texttt{emcee}~\cite{Foreman-Mackey:2012any} beyond $30$ autocorrelation times.

The model credits a BH immediately with the gain during a burst, which is valid only for a burst that ends within the time available. The burst lasts about $t_{\rm eff}$, the time in which star formation and its outflows consume the compacted gas, longer than its free-fall time by about $1/\epsilon_*^{\rm c}$~\cite{Urrutia:2026ejd}. In $20\%$ of the fit to quasars ($27\%$ with the cap), $t_{\rm eff}$ at $z=8$ exceeds the age of the Universe and we discard these samples. In the joint fit $t_{\rm eff}$ stays shorter than the age of the Universe in every sample, with $t_{\rm eff}(z=8)=160\,$Myr ($55$--$395\,$Myr at $95\%$).

We compare classes of seeds through the regions drawn in Figs.~\ref{fig:sub}--\ref{fig:story} and~\ref{fig:seeds}. Light seeds, the remnants of Pop-III stars, have $m_{\rm seed}\leq10^{2.5}M_\odot$, form in haloes below the atomic-cooling threshold~\cite{Oh:2001ex}, $3\times10^{7}M_\odot$ at $z=10$, and have $n_{\rm seed}\geq0.1\,{\rm cMpc^{-3}}$ at $z=10$~\cite{Regan:2024seeds}. Heavy seeds as rare as Lyman--Werner direct collapse have $10^4\leq m_{\rm seed}/M_\odot\leq10^6$~\cite{Bromm:2003,Begelman:2006} and $n_{\rm seed}\leq10^{-4}\,{\rm cMpc^{-3}}$ at $z=10$~\cite{Dijkstra:2014dcbh,OBrennan:2025}. The red region also places them in atomic-cooling haloes, $3\times10^{7}$--$1.7\times10^{8}M_\odot$ at $z=10$~\cite{Regan:2024seeds}, a condition that the Bayes factor below does not impose. The dots of the figures are the best fits inside the regions, found by Nelder--Mead minimisation from several starts. The landscape is rough, so their $-2\ln\mathcal{L}$ are upper bounds. Panels (b) of Figs.~\ref{fig:sub} and~\ref{fig:super} follow these points in the progenitor of a halo of $10^{13}M_\odot$ at $z=6$, and show the most massive of $400$ realisations of its mergers~\cite{Lacey:1993iv,Urrutia:2026ejd}.

{We quantify the preference between classes of seeds in two ways. The first compares their best fits. For each class, we convert the difference $-2\Delta\ln\mathcal{L}$ between its best fit and the global best fit into Gaussian standard deviations, using the $\chi^2$ distribution with two degrees of freedom, the seed mass and density. Seeds below $10^{2.5}M_\odot$ are within $-2\Delta\ln\mathcal{L}\simeq1.4$ of the best fit ($0.7\sigma$). Heavy seeds of $10^{5.4}$--$10^{6}M_\odot$ worsen the fit by $\simeq14$ ($3.3\sigma$), whatever their abundance, and heavy seeds as rare as Lyman--Werner direct collapse by $\simeq16$ ($3.6\sigma$) when they form in haloes of $\sim10^{10}M_\odot$ at $z=10$, the progenitors of the hosts of the LRDs. The second way compares the shares of the posterior, through the Bayes factor $B$~\cite{Kass:1995loi}, the ratio of the posterior odds of two classes to their prior odds. The remnants of Pop-III stars hold $4.6\%$ of the prior and $41\%$ of the posterior of the joint fit. Heavy seeds as rare as direct collapse hold $19\%$ of the prior but none of the posterior samples. With about $950$ independent samples, this bounds their posterior share from above and gives $B>500$ at $95\%$ confidence, or $>3.1\sigma$ when $1/(1+B)$ is read as a two-sided probability.}

\begin{table}
\centering
\begin{tabular}{lcccc}
\hline\hline
 & prior & {~masses of the quasars, capped~} & ~masses of the quasars~ & ~masses of the quasars + LRDs \\
\hline
$\xi^2$ & $[0.01,\,0.15]$ & {$0.07^{+0.05}_{-0.04}$} & $0.07^{+0.05}_{-0.04}$ & $0.049^{+0.016}_{-0.014}$ \\
$\log_{10} f_{\rm BH}^{\rm c}$ & $[-5,\,-1]$ & {$-2.90^{+1.3}_{-1.4}$} & $-2.68^{+1.2}_{-1.4}$ & $-2.01^{+0.21}_{-0.26}$ \\
$\log_{10}\epsilon_*^{\rm c}$ & $[-5,\,-1]$ & {$-2.71^{+1.1}_{-0.99}$} & $-2.49^{+1.1}_{-1.1}$ & $-3.63^{+0.33}_{-0.47}$ \\
$p_{\rm BH}$ & $[0,\,1]$ & {$0.53^{+0.33}_{-0.36}$} & $0.55^{+0.32}_{-0.34}$ & $0.77^{+0.16}_{-0.26}$ \\
$\log_{10} f_{\rm Edd}^{\rm thr}$ & $[-1,\,2]$ & {$0.42^{+1.1}_{-0.95}$} & $0.42^{+1.1}_{-0.97}$ & $0.34^{+0.15}_{-0.22}$ \\
$z_{\rm seed}$ & $[12,\,40]$ & {$27.1^{+8.3}_{-8.8}$} & $26.3^{+9.4}_{-8.9}$ & $25.8^{+9.3}_{-8.4}$ \\
{$\log_{10}(M_{\rm h,seed}/M_\odot)$} & $[5,\,10]$ & {$8.23^{+1.2}_{-1.3}$} & $7.78^{+1.5}_{-1.8}$ & $6.32^{+1.30}_{-0.93}$ \\
{$\log_{10}(m_{\rm seed}/M_\odot)$} & $[1,\,10]$ & {$4.92^{+1.3}_{-1.1}$} & $3.53^{+2.1}_{-1.7}$ & $2.42^{+1.13}_{-0.98}$ \\
$\log_{10} f_{\rm occ}$ & $[-10,\,0]$ & {$-1.6^{+1.0}_{-1.3}$} & $-2.1^{+1.4}_{-1.9}$ & $-1.19^{+0.82}_{-1.17}$ \\
\hline\hline
\end{tabular}
\caption{Priors and posteriors (median and $16$--$84\%$ interval). $\xi^2$: fraction of its specific angular momentum that the gas keeps in a compaction; {$f_{\rm BH}^{\rm c}$: share of the compacted gas that the BH can accrete;} $\epsilon_*^{\rm c}$: efficiency of star formation per free-fall time in the compacted gas; {$p_{\rm BH}$: probability that a major merger removes the angular momentum of the gas;} $f_{\rm Edd}^{\rm thr}$: feeding rate, in Eddington units, above which the BH is enveloped; $z_{\rm seed}$, $M_{\rm h,seed}$: redshift and halo mass at which seeding starts; $m_{\rm seed}$: seed mass; $f_{\rm occ}$: probability that a halo crossing the threshold is seeded~\cite{Urrutia:2026ejd}. {The fits to the masses, with the cap and without it, are shown after the cut on long bursts.} Flat priors, with $m_{\rm seed}\leq10^{-1.8}M_{\rm h,seed}$.}
\label{tab:post}
\end{table}

\begin{figure}
\centering
\includegraphics[width=\textwidth]{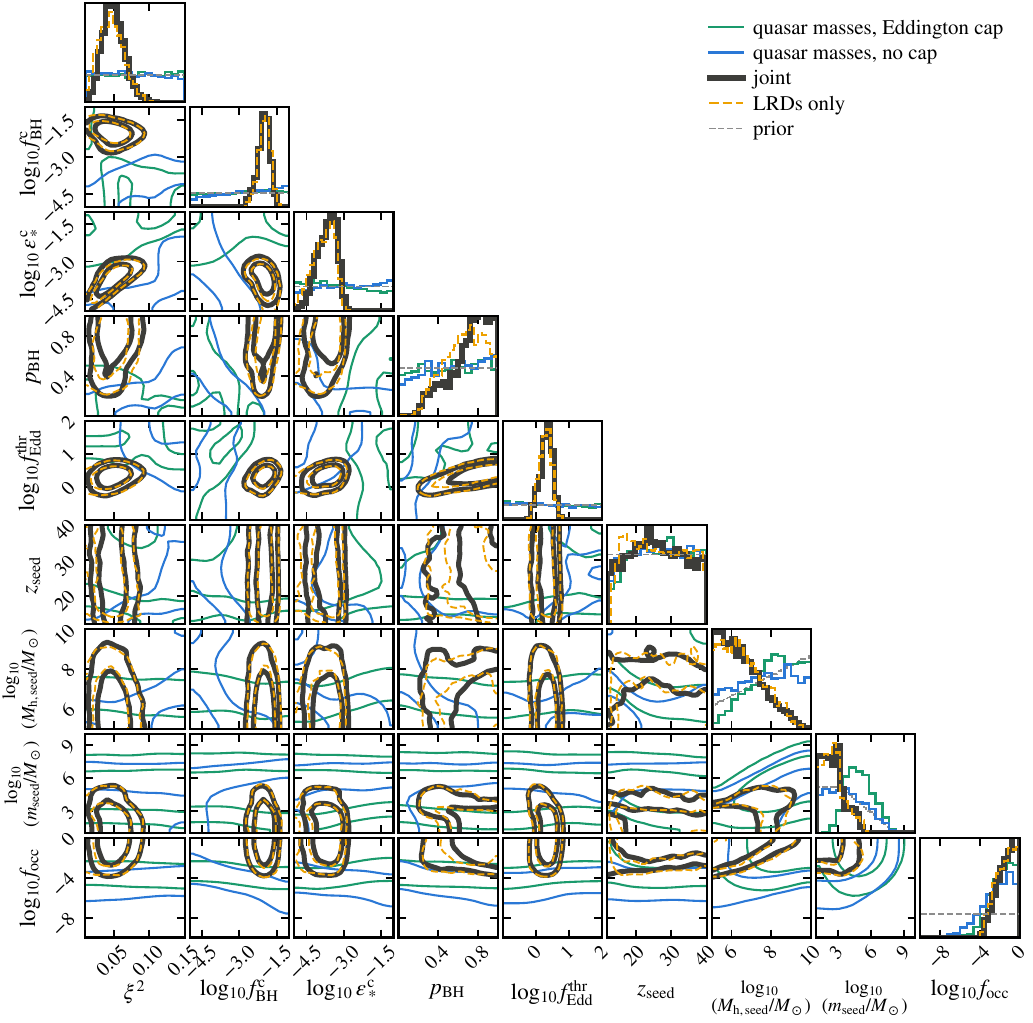}
\caption{Posteriors of the  parameters in the fits to the masses of the quasars: {with the cap (green) and} without the cap (blue, {both} before the bursts longer than the age of the Universe are discarded - Table~\ref{tab:post} gives {them} after the cut); in the joint fit (thick black); and in the fit to the LRDs alone (orange dashed, from Ref.~\cite{Urrutia:2026ejd}, whose prior is $f_{\rm occ}\geq10^{-4}$). {The last two agree. Here $M_{\rm h,seed}$ is the parameter of the fit, the halo mass of seeding at $z_{\rm seed}$; Figs.~\ref{fig:sub}--\ref{fig:story} and~\ref{fig:seeds} show the threshold mass at $z=10$, $M_{\rm thr}(10)$.} The grey dashed lines show the priors of our fits. The displayed contours are at the $68$ and $95\%$ CLs.}
\label{fig:corner}
\end{figure}

\clearpage
\subsection*{Heavy seeds that are less rare}

\begin{figure}
\centering
\includegraphics[width=\textwidth]{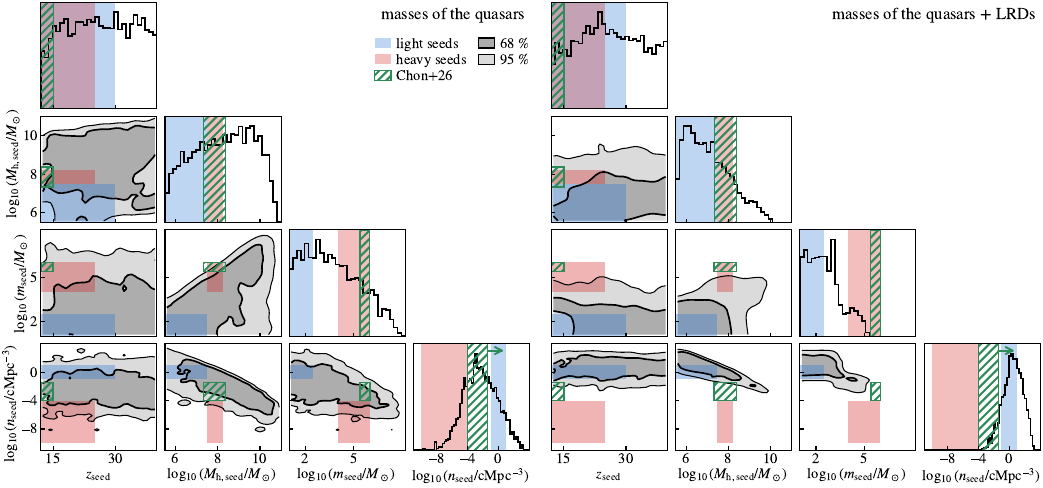}
\caption{Posterior of the seed parameters in the fit to the masses of the quasars (left) and in the joint fit (right); $M_{\rm h,seed}$ and $n_{\rm seed}$ at $z=10$, as in Fig.~\ref{fig:sub}(a). {They are compared with} the regions of Figs.~\ref{fig:sub}--\ref{fig:story}: light seeds, the remnants of the first stars (blue), and heavy seeds from Lyman--Werner direct collapse in atomic-cooling haloes (red)~\cite{Regan:2024seeds,Dijkstra:2014dcbh}, and the heavy seeds of Ref.~\cite{Chon:2026} (hatched; the arrow extends their density to all supermassive stars above $10^5M_\odot$~\cite{Ishiyama:2025sms}).}
\label{fig:seeds}
\end{figure}

{Fig.~\ref{fig:seeds} plots the seed parameters of the fit to the masses of the quasars and of the joint fit against the expected ranges.} Ref.~\cite{Chon:2026} finds in simulations that heavy seeds are far more common than those of Lyman--Werner direct collapse (hatched): {they have masses of} $10^{5.4}$--$10^{6}M_\odot$, {form} at $z\leq15$, {and reach} up to $4\times10^{-2}$ seeds per ${\rm cMpc^3}$ at $z=10$ in our extrapolation, {in which each of their $62$ candidate haloes forms eight seeds, as in their second zoomed simulation}. {In the fit to the masses of the quasars alone, these seeds} give six times fewer LRDs than observed. In the joint fit they {worsen the fit by} $-2\Delta\ln\mathcal{L}\simeq14$, as much as any seed of their mass, while {forming the seeds only at $z\leq15$ worsens it by just $0.2$. They are therefore disfavoured by their mass, not by their abundance or their late formation.} The LRDs ask for seeds that are common and preferably light.

These seeds could also be seen as they form, as in the sub-Eddington scenario of the main text. They form at $z\leq15$ and we quote their density at $z=10$, so we assume a constant formation rate between these redshifts, over $200\,$Myr, instead of the $750\,$Myr between $z=20$ and $6$ that we take for Lyman--Werner direct collapse. If each envelope lasts $3\,$Myr, the density of envelopes in that period can reach $6\times10^{-4}\,{\rm cMpc^{-3}}$, so their number is not the problem. Their luminosities are. Even a $10^6M_\odot$ seed radiating at its Eddington limit reaches only $M_{5100}=-20.8$, and about a third of the LRDs observed at $4.5<z<4.9$ are brighter~\cite{2025arXiv250902662M}.

\subsection*{Robustness of the limit on the seed mass}

We repeat the joint fit under different assumptions about the data and about the growth of the BHs. Table~\ref{tab:robust} lists the results. Each entry is the $-2\Delta\ln\mathcal{L}$ of a class of seeds, found as before by Nelder--Mead minimisation from several starts.

\textit{Seed mass.} We fix $m_{\rm seed}$ and refit the other eight parameters. The likelihood varies little from $10$ to $10^5M_\odot$ and falls steeply at higher masses. We therefore obtain only an upper limit, $m_{\rm seed}<1.2\times10^5M_\odot$ at $95\%$ confidence ($-2\Delta\ln\mathcal{L}=3.84$), which we quote as $10^5M_\odot$ in the main text.

\textit{Observational uncertainties.} Seeds of $2.5\times10^5$--$10^6M_\odot$ remain disfavoured when we omit any one of the four sets of LRD data, by $-2\Delta\ln\mathcal{L}=6.6$--$10.5$. The preference for lighter seeds weakens when we add a floor of $0.3$ or $0.5\,$dex in quadrature to the uncertainties of the abundances, or of $0.3\,$dex to those of all the number densities. The significance against these heavy seeds then falls from $3.3\sigma$ to $2.3$--$2.5\sigma$, and similarly for the seeds of Ref.~\cite{Chon:2026}. We also let seeds as rare as those of Lyman--Werner direct collapse form in haloes of any mass. The best fit then places them in the progenitors of the hosts of the LRDs, and is still worse than the unrestricted fit by $-2\Delta\ln\mathcal{L}\simeq16$ ($3.6\sigma$), or by $2.1$--$3.2\sigma$ with the same floors.

\textit{Envelope luminosity.} We let the envelope radiate at $F\,L_{\rm Edd}$, so that the BH mass inferred from a given luminosity scales as $1/F$. With $F=2$ the fit is almost unchanged. With $F=0.5$ and $0.3$ the fit worsens by $-2\Delta\ln\mathcal{L} = 6.7$ and $10.7$, and heavy seeds remain disfavoured. With $F=0.1$ the preference for lighter seeds largely disappears, but the fit to the data is much poorer, by $28$. The data therefore support envelopes close to the Eddington luminosity, as we assume.

\textit{Accretion onto small BHs.} We take the share $f_{\rm BH}^{\rm c}$ of the compacted gas that a BH accretes to be independent of its mass. Simulations find that stellar remnants can grow rapidly in the dense gas of a galactic nucleus~\cite{Lupi:2015wxp}, but the share that they capture is uncertain. The assumption matters only for the lightest seeds. If BHs below $10^4M_\odot$ capture a share ten times smaller, Pop-III remnants still fit the data ($-2\Delta\ln\mathcal{L}=2.5$). With a share thirty or a hundred times smaller they do not ($8.3$ and $97$). If the bursts give nothing to BHs below $10^4M_\odot$, the seeds must be heavier than about $10^3M_\odot$. The best fit, with seeds of $\sim10^4M_\odot$, does not change in any of these cases.

\textit{Quasar masses.} The fit does not rely on the scatter of the virial masses. Without it, the heaviest BH that the model expects in each survey volume is at most $0.22\,$dex lighter than the heaviest one measured, well within the uncertainty of the virial estimates. With the scatter, the model expects $14$ BHs measured above $1.5\times10^9M_\odot$ at $7.5<z<8$, where two are known. About one in seven of these BHs would therefore have to shine as a quasar.

\begin{table}
\centering
\setlength{\tabcolsep}{3.5pt}
\begin{tabular}{lccccccccc}
\hline\hline
$\log_{10}(m_{\rm seed}/M_\odot)$ & $1$ & $2$ & $3$ & $4$ & $4.5$ & $5$ & $5.2$ & $5.4$ & $6$ \\
$-2\Delta\ln\mathcal{L}$ & $2.4$ & $2.4$ & $0.8$ & $0.2$ & $0.5$ & $1.6$ & $6.6$ & $13.8$ & $36.8$ \\
\hline\hline
\end{tabular}

\vspace{8pt}
\begin{tabular}{lccc}
\hline\hline
 & best fit & heavy seeds & light seeds \\
\hline
Fiducial & $0$ & $13.9$ & $1.4$ \\
\hline
Envelope at $2\,L_{\rm Edd}$ & $0.1$ & $12.3$ & $4.4$ \\
Envelope at $0.5\,L_{\rm Edd}$ & $6.7$ & $9.5$ & $0.0$ \\
Envelope at $0.3\,L_{\rm Edd}$ & $10.7$ & $8.6$ & $0.0$ \\
Envelope at $0.1\,L_{\rm Edd}$ & $28.2$ & $1.4$ & $4.4$ \\
\hline
Floor of $0.3\,$dex, abundances & -- & $8.7$ & $3.9$ \\
Floor of $0.5\,$dex, abundances & -- & $7.8$ & $3.8$ \\
Floor of $0.3\,$dex, all densities & -- & $7.7$ & $1.1$ \\
Without the abundances & -- & $7.3$ & -- \\
Without the UV luminosity function & -- & $6.6$ & -- \\
Without the optical luminosity function & -- & $6.9$ & -- \\
Without the sizes & -- & $10.5$ & -- \\
\hline
$f_{\rm BH}^{\rm c}/10$ below $10^4M_\odot$ & $-0.2$ & -- & $2.5$ \\
$f_{\rm BH}^{\rm c}/30$ below $10^4M_\odot$ & -- & -- & $8.3$ \\
$f_{\rm BH}^{\rm c}/100$ below $10^4M_\odot$ & $-0.2$ & -- & $97$ \\
\hline\hline
\end{tabular}
\caption{Tests of the joint fit. Entries give $-2\Delta\ln\mathcal{L}$. The upper table compares each fixed seed mass with the overall best fit. In the lower table, the first numerical column compares the best fit for each variant with the fiducial fit when both use the same data. The last two columns compare heavy seeds ($2.5\times10^5$--$10^6M_\odot$) and light seeds ($\leq300\,M_\odot$) with the best fit in the same row.}
\label{tab:robust}
\end{table}

\subsection*{The faint end of the luminosity function}

BHs cannot be lighter than their seeds, so the faintest LRDs probe the seed mass. A newborn seed at its Eddington luminosity has $M_{5100}^{\rm Edd}=-20-2.5\log_{10}[m_{\rm seed}/(4.6\times10^5M_\odot)]$, and the envelope can be fainter if it persists below the Eddington rate. Table~\ref{tab:faint} gives the luminosity function at $4.5<z<4.9$ for the best fit at each seed mass. The density of the faintest bin of Ref.~\cite{2026arXiv260407138R}, not corrected for completeness, already exceeds the prediction for seeds of $10^{5.4}M_\odot$ by more than an order of magnitude.

\begin{figure}
\centering
\includegraphics[width=\textwidth]{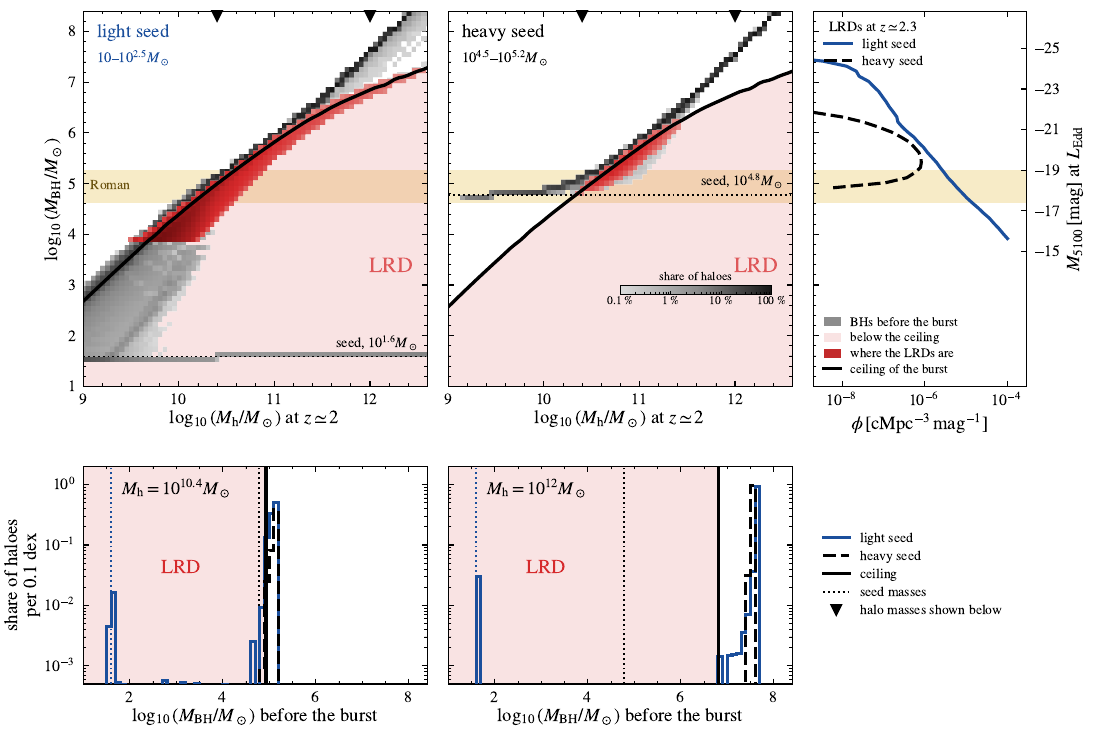}
\caption{Upper panels: Halo mass and BH mass at $z\simeq2$ for two samples of the joint fit, with a light seed (left) and a heavy seed (centre). Black line: ceiling $M_{\rm max}$ of the burst; a BH below it is enveloped (pale red). Dark red: where the LRDs are, i.e., the luminosity function split by halo mass and by the mass of the BH when it is seen (computed down to $M_{5100}=-15.5$). Grey: BH mass before the burst, as the share of the haloes of each mass per $0.1\,$dex. Dotted: seed mass. Yellow: magnitudes that Roman will open. Right: luminosity functions of the two samples at $z=2.3$; the right axis gives $M_{5100}$ of an envelope at the Eddington luminosity of the BH. Lower panels: distribution of the BH mass before the burst in haloes of $10^{10.4}$ and $10^{12}M_\odot$ (triangles).}
\label{fig:plane}
\end{figure}

The contrast grows towards low redshift. A BH is enveloped only if its mass is below $M_{\rm max}=f_{\rm BH}^{\rm c}M_{\rm g}\,t_{\rm Sal}/(f_{\rm Edd}^{\rm thr}\,t_{\rm eff})$, where $M_{\rm g}$ is the mass of the compacted gas. This ceiling hardly rises with time, whereas BHs can only grow, so late LRDs are BHs that have barely grown. Fig.~\ref{fig:plane} shows this for two samples of the joint fit. With a light seed, some BHs lie below the ceiling in haloes of every mass. With a heavy seed, LRDs are left only in haloes of $10^{10.4}$--$10^{11.5}M_\odot$.

Fig.~\ref{fig:story}(d) shows the resulting luminosity function at $z=2.3$ for every sample of the joint fit. It is a prediction: the fit uses the number densities of Refs.~\cite{2026arXiv260700084K,Ma:2026ele} at this redshift, but not their luminosity functions. Its bright end depends on the few BHs that have not grown and is not robust. At $z=2.3$ the rest-frame $5100\,$\AA\ falls in the $H$ band of the Nancy Roman telescope, with $M_{5100}=m_H-45.1$. The deep tier of its High-Latitude Wide-Area Survey will reach $m_H\simeq27.7$ over $19.2\,{\rm deg}^2$~\cite{Zasowski:2025gki}, i.e., $M_{5100}\simeq-17.4$. Table~\ref{tab:roman} lists the LRDs expected there for complete and pure samples: seeds above $10^{4.5}M_\odot$ leave ten times fewer at $-19<M_{5100}<-18$ than lighter ones, and none one magnitude fainter. The selection also needs the fainter rest-frame UV light, and the model is least tested at these redshifts, where we stop the simulation and it has no quenching of star formation.

\begin{table}
\centering
\begin{tabular}{lccccc}
\hline\hline
$\log_{10}(m_{\rm seed}/M_\odot)$ & $M_{5100}^{\rm Edd}$ & $-19$ & $-18$ & $-17$ & $-16$ \\
\hline
$2$ & $-10.8$ & $-4.15$ & $-3.76$ & $-3.39$ & $-3.02$ \\
$3.5$ & $-14.6$ & $-4.09$ & $-3.78$ & $-3.56$ & $-3.42$ \\
$4$ & $-15.8$ & $-4.22$ & $-4.01$ & $-3.96$ & $-4.61$ \\
$4.5$ & $-17.1$ & $-4.33$ & $-4.38$ & $-5.44$ & -- \\
$5$ & $-18.3$ & $-4.85$ & $-6.79$ & -- & -- \\
$5.4$ & $-19.3$ & $-5.05$ & -- & -- & -- \\
\hline\hline
\end{tabular}
\caption{Predicted optical luminosity function of LRDs at $4.5<z<4.9$. Each row corresponds to the best fit at a fixed seed mass. $M_{5100}^{\rm Edd}$ is the magnitude of the seed radiating at its Eddington limit. The last four columns give $\log_{10}[\phi/({\rm cMpc^{-3}\,mag^{-1}})]$ in bins one magnitude wide centred on the indicated $M_{5100}$. A dash denotes an empty bin.}
\label{tab:faint}
\end{table}

\begin{table}
\centering
\begin{tabular}{lcc}
\hline\hline
$m_{\rm seed}/M_\odot$ & $-19<M_{5100}<-18$ & $-18<M_{5100}<-17$ \\
\hline
$\leq10^{2.5}$ & $530$ ($360$--$840$) & $1600$ ($1200$--$2400$) \\
$10^{2.5}$--$10^{3.5}$ & $840$ ($500$--$1600$) & $2200$ ($1400$--$3800$) \\
$10^{3.5}$--$10^{4.5}$ & $460$ ($220$--$950$) & $400$ ($55$--$1500$) \\
$>10^{4.5}$ & $51$ ($4$--$130$) & $0$ ($0$--$4$) \\
\hline\hline
\end{tabular}
\caption{LRDs expected at $2.10<z<2.55$ in the deep tier of the Roman High-Latitude Wide-Area Survey ($19.2\,{\rm deg}^2$), as a function of seed mass: median and $68\%$ interval over the samples of the joint fit. The fainter bin is close to the $5\sigma$ limit, $M_{5100}\simeq-17.4$.}
\label{tab:roman}
\end{table}

\end{document}